\documentclass[letterpaper]{article} 
\usepackage{aaai2027}                
\usepackage[hyphens]{url}            
\usepackage{graphicx}                
\usepackage{natbib}                  
\usepackage{caption}                 
\usepackage{amsmath}
\usepackage{amssymb}
\usepackage{booktabs}
\usepackage{multirow}
\usepackage{xcolor}
\title{M0TET: Role-agnostic Multi-pitch Estimation for Vocal Ensembles}
\author{
    Junyoung Koh\textsuperscript{\rm 1,2}\quad
    Hao-Wen Dong\textsuperscript{\rm 1}
}
\affiliations{
    \textsuperscript{\rm 1}University of Michigan\\
    \textsuperscript{\rm 2}Yonsei University\\
    solbon1212@yonsei.ac.kr, hwdong@umich.edu
}

\usepackage[capitalise,noabbrev]{cleveref}

\newcommand{\ci}[1]{{\scriptsize${\pm}#1$}}
\begin{document}
\maketitle

\begin{abstract}
Multi-pitch estimation for vocal ensembles aims to track and estimate the fundamental frequency for each singer in a vocal ensemble.
However, most existing models either predict an unordered set of pitches or assign outputs to fixed roles, typically soprano, alto, tenor and bass (SATB), limiting their applicability to ensembles with varying vocal compositions.
In this paper, we present \textbf{M0TET}, a role-agnostic multi-pitch estimation model for vocal ensembles that accommodates varying vocal compositions without assigning fixed roles to the output stems.
Given an audio mixture, M0TET predicts five output \emph{slots}, each consisting of a pitch trajectory, a voicing activity, and a timbre embedding.
To increase the separability of the timbre embedding, we introduce a new Slot-Batch Contrastive Loss (SBCL) that pulls the timbre embedding of each voiced frame toward the mean embedding of its own slot and pushes it away from all other mean embeddings of other active slots in the minibatch.
Averaged over six training seeds at a 50-cent tolerance, M0TET achieves a per-voice pitch F1 of 0.850 on jaCappella, 0.932 on Cantoria, 0.871 on ACappellaSet, and 0.813 on the held-out Dagstuhl ChoirSet, while its reference-free slot clustering matches the oracle voice assignment to within 0.002 pitch F1 on jaCappella.
\end{abstract}

\begin{links}
    \link{Project page}{https://junst.github.io/M0TET/}
    \link{Code}{https://github.com/Junst/M0TET}
\end{links}

\section{Introduction}\label{sec:intro}

Estimating the fundamental frequency (F0) of every simultaneously active singer in a vocal ensemble recording, also known as vocal ensemble multi-pitch estimation (MPE), is a long-standing topic of research in music information retrieval. Vocal ensemble MPE is used to generate stem-aligned annotations for choral datasets, as a core component of voice-specific pitch correction, and as an input for voice-aware lyric alignment. All of these applications require each pitch trajectory to be attributed to a specific voice across the whole piece.

However, existing approaches struggle to accommodate ensembles with varying numbers and types of voices while maintaining consistent voice attribution over time.
These methods typically address only one aspect of this problem, either estimating pitches without singer attribution or assigning voices according to predefined roles.

In this paper, we present \textbf{M0TET} (\textbf{M}ulti-F\textbf{0} estimation with \textbf{T}imbre-aware \textbf{E}nsemble \textbf{T}ranscription), a vocal ensemble MPE model that emits a fixed pool of $N$ output slots, each an interchangeable track binding to any singer rather than a fixed voice type.
Each slot independently predicts a pitch trajectory, a voicing activity, and a timbre embedding.
During training, permutation-invariant matching establishes the correspondence between output slots and reference singers independently for each segment.
To learn discriminative timbre representations, we introduce \emph{Slot-Batch Contrastive Loss} (SBCL), which contrasts timbre embeddings across active slots in the minibatch without requiring voice-type or singer-identity labels.
It supervises slot consistency only over the short windows seen during training, yet the learned embeddings let voice identities be recovered consistently across segments at inference, with an explicit stitching pass reordering at most $1.0\%$ of segments.

\noindent Our contributions are as follows.
\begin{enumerate}
    \item We formulate per-voice MPE as variable-cardinality slot prediction with a fixed pool of $N$ outputs trained by utterance-level permutation-invariant matching, without Soprano-Alto-Tenor-Bass (SATB) labels or canonical voice ordering.
    \item We introduce \emph{Slot-Batch Contrastive Loss} (SBCL), a slot-structured InfoNCE objective that contrasts each voiced frame embedding against the slot means of the minibatch (\cref{sec:method}), and show that voice-type and singer separability emerge among training-dataset recordings, without either label appearing in the loss.
    \item We show that the learned slot embeddings enable reference-free per-voice attribution at deployment, recovering the oracle assignment to within $0.010$ pitch F1 with no reference (\cref{sec:results}), and organize training recordings by voice type and by singer.
\end{enumerate}

\begin{figure*}[!t]
\centering
\includegraphics[width=0.98\textwidth]{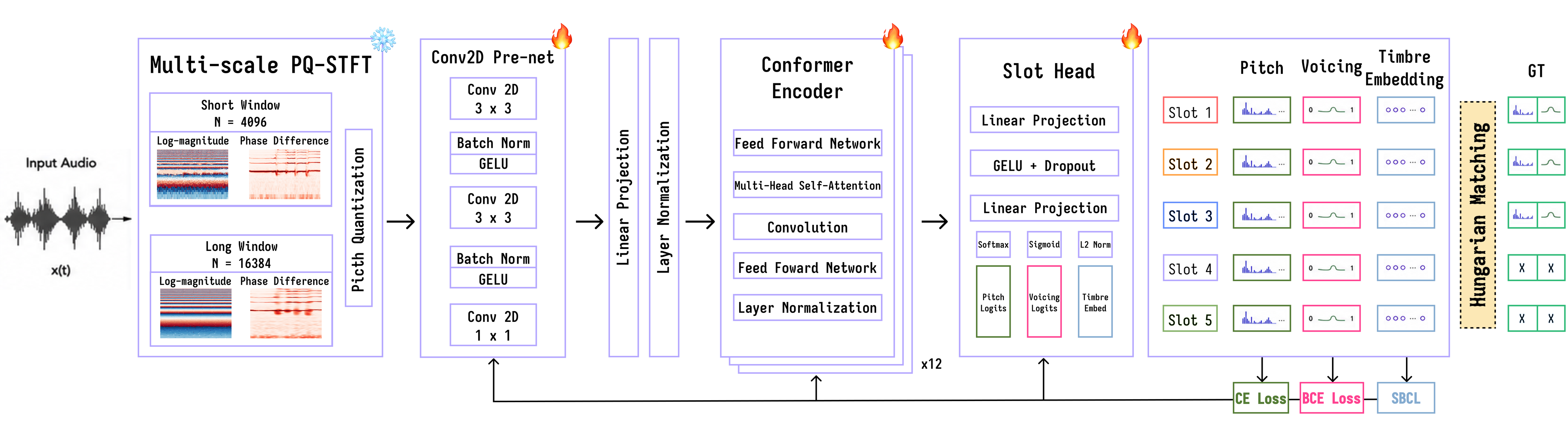}
\caption{M0TET architecture. A multi-scale PQ-STFT, a Conv2D pre-net, and a 12-block RoPE Conformer encoder feed an output head that projects to a fixed pool of $N$ slots. Each slot predicts a categorical distribution over 360 pitch bins and an inactive class, a binary voicing probability, and an L2-normalized timbre embedding learned through SBCL.}
\label{fig:architecture}
\end{figure*}

\section{Related Work}\label{sec:related}

\paragraph{Vocal ensemble multi-pitch estimation.}
Before neural models, vocal ensemble transcription was posed as probabilistic latent component analysis over a dictionary of singer templates, with a separate stage assigning the detected pitches to voices~\cite{schramm2017msingers,mcleod2017polyphonic}. Multi-pitch streaming clusters detected pitch contours into sources by their harmonic structure under cannot-link constraints~\cite{duan2014streaming}. \citet{cuesta2020multif0} established vocal ensemble MPE with a CNN operating on the harmonic constant-Q transform (HCQT) of \citet{bittner2017deep}. Their model predicts an unordered set of active F0s per frame, which accommodates variable voice counts but offers no per-voice attribution. A lighter-weight HCQT variant reduced the inference cost~\cite{bittner2022lightweight}. Evaluation datasets with per-voice F0 include the Dagstuhl ChoirSet~\cite{rosenzweig2020dagstuhlchoirset}, ESMUC~\cite{cuesta2022thesis}, MedleyVox~\cite{lee2023medleyvox}, Cantoria~\cite{cuesta2022cantoria}, jaCappella~\cite{yoshii2023jacappella}, and ACappellaSet~\cite{pan2025acappellaset}. A complementary line of work commits each output to a canonical Soprano, Alto, Tenor, or Bass role~\cite{cuesta2022voiceassign}, which fits classical ensembles but does not extend to pop, K-pop, and idol-group arrangements~\cite{suda2024fruitsmusic,suda2025idolsongsjp}.

\paragraph{Permutation-invariant training.}
Introduced for speech separation as PIT~\cite{yu2017permutation} and refined by its utterance-level variant uPIT~\cite{kolbaek2017multitalker}, permutation-invariant training is the standard remedy for unordered multi-source outputs and underlies modern speech separation models such as Conv-TasNet~\cite{luo2019convtasnet} and SepFormer~\cite{subakan2021sepformer}.
A complementary line of work treats unordered output as set prediction with bipartite matching, as in DETR~\cite{carion2020detr} and Slot Attention~\cite{locatello2020slotattention}. These methods decide which output matches which reference within one example, but give the output no identity that persists across segments.

\paragraph{Embedding-based separation and identity representations.}
Deep clustering groups a per-bin embedding into separation masks~\cite{hershey2016wsj0mix}, deep attractor networks pull each source toward a learned centroid~\cite{chen2017deepattractor}, and end-to-end diarization handles an unknown speaker count with one attractor each~\cite{horiguchi2020eendeda}. Wavesplit clusters per-source identity vectors over permutation-invariant outputs~\cite{zeghidour2021wavesplit}, and EEND-VC and MS-VBx combine local multi-stream outputs with global clustering of speaker vectors~\cite{kinoshita2021eendvc,delcroix2023msvbx}. These systems train their identity vectors with speaker labels. Speaker embeddings~\cite{snyder2018xvector,desplanques2020ecapa} likewise capture voice identity stably across acoustic conditions under identity supervision, and timbre representations have been used to make music transcription instrument-agnostic~\cite{cwitkowitz2024timbretrap}. Contrastive objectives such as InfoNCE~\cite{oord2018cpc} learn without class labels, with in-batch negatives in SimCLR~\cite{chen2020simclr} and a momentum queue in MoCo~\cite{he2020moco}, while the softmax GE2E loss~\cite{wan2018ge2e}, prototypical networks~\cite{snell2017prototypical} and supervised contrastive learning~\cite{khosla2020supcon} pull each example toward its class centroid.

\section{Method}\label{sec:method}

M0TET maps a 30-second mixture to a fixed pool of $N$ output slots in three stages, shown in \cref{fig:architecture}, with pool size $N$ written $V_{\max}$ in the equations. A multi-scale pitch-quantized STFT front end (\cref{sec:phase_features}) places the mixture energy on a 20-cent log-pitch grid and adds wrapped phase-difference channels. A Conformer encoder then produces, for each slot and frame, a pitch distribution, a voicing activity, and a timbre embedding (\cref{sec:architecture}). Training aligns the $N$ slots to the reference voices per segment with utterance-level permutation-invariant matching, and Slot-Batch Contrastive Loss shapes the timbre embeddings into a voice-discriminative space (\cref{sec:train_obj}).

\subsection{Multi-Scale PQ-STFT Input}
\label{sec:phase_features}
We represent the input on the same 20-cent log-frequency grid used to quantize the pitch targets~\cite{cheuk2020impact}.
The harmonic constant-Q transform (HCQT) naturally provides a log-frequency representation, but its filterbank is expensive to recompute each epoch when mixtures are re-augmented on the fly, and STFT inputs have been shown to outperform it for vocal-ensemble multi-pitch estimation~\cite{koh2026revisiting}. We instead use a pitch-quantized STFT (PQ-STFT), which is an existing nearest-bin resampling of the STFT rather than a new transform: we compute STFTs with windows of 4096 and 16384 samples~\cite{dressler2006sinusoidal} at 44.1\,kHz and hop 256, and for each target pitch bin select the DFT bin whose center frequency is closest to that pitch. Unlike a weighted filterbank, this selects DFT bins directly and maps each scale onto a shared 360-bin log-pitch axis. The long window resolves low voices, and the short window keeps time resolution.

The log-magnitude of the PQ-STFT recovers the active F0s but discards phase-derived information. As an inexpensive input enhancement, we add a wrapped adjacent-frame phase-difference channel per scale, which carries cues beyond magnitude such as fine frequency deviations,
\begin{equation}
\begin{split}
D_r[t,k] = \tfrac{1}{\pi}\,\mathrm{wrap}\bigl(&\angle\tilde{X}_r[t,\omega(k)] \\
&- \angle\tilde{X}_r[t{-}1,\omega(k)]\bigr) \in [-1,1),
\end{split}
\label{eq:phase_diff}
\end{equation}
computed on the linear-frequency STFT $\tilde{X}_r$ at the DFT bin $\omega(k)$ nearest to each pitch center $k$ and re-indexed onto the pitch grid. It is closely related to instantaneous frequency~\cite{muller2021fundamentals} but omits the expected bin phase advance, and the same discrete phase difference appears in prior deep-salience representations~\cite{bittner2017deep}. Stacking the log-magnitude and phase-difference channels of both scales yields the 4-channel input.

\subsection{Architecture}
\label{sec:architecture}
The 4-channel input tensor of shape $T \times F_p \times 4$ first passes through a Conv2D pre-net composed of two $3{\times}3$ convolutions with 32 then 64 channels, followed by a $1{\times}1$ projection to a single channel.
The pitch axis is then linearly projected to a 256-dimensional model space and layer-normalized, and the resulting sequence of length $T$ is processed by 12 Conformer~\cite{gulati2020conformer} blocks with rotary positional encoding~\cite{su2021rope}, 4 attention heads, FFN dimension 1024, depthwise convolution kernel size 31, and dropout 0.1.
The output head emits, per frame and per slot $v \in \{1,\dots,V_{\max}\}$, pitch logits over 361 classes, comprising 360 pitch bins of 20 cents from 32.70\,Hz (C1) to about 2069\,Hz and an explicit ``inactive'' class, a binary voicing logit, and a 64-dimensional L2-normalized timbre embedding. At inference a slot frame is voiced if its voicing probability exceeds $0.5$ and the argmax over the 361 classes is not the inactive class, and its pitch is that argmax. The threshold is fixed and is not tuned per dataset.

\begin{figure}[!t]
\centering
\includegraphics[width=\columnwidth]{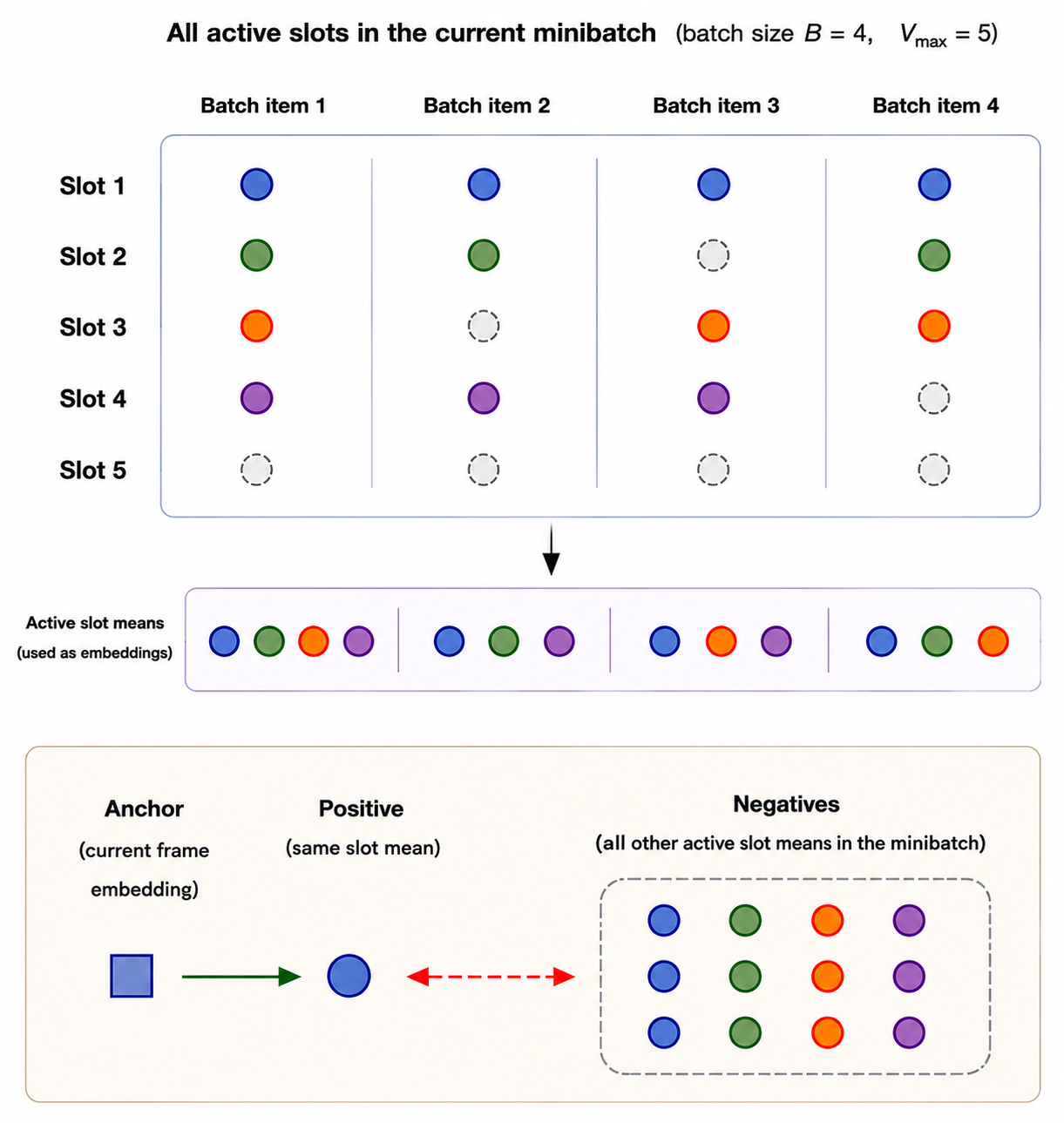}
\caption{Slot-Batch Contrastive Loss (SBCL). Each slot of each segment contributes a voicing-masked mean timbre embedding.}
\label{fig:infonce_method}
\end{figure}

\subsection{Training Objective}
\label{sec:train_obj}
The $N$ output slots carry no canonical ordering, so the model cannot be supervised by tying slot $v$ to a fixed reference voice. Before computing any loss, we therefore align slots to reference voices with utterance-level permutation-invariant training (uPIT)~\cite{kolbaek2017multitalker,yu2017permutation}, and apply the losses only to the matched pairs.

\paragraph{Hungarian matching.}
Let $v$ index the $V_{\max}$ slots and $u$ the reference voices, padded with inactive targets to $V_{\max}$ when fewer voices are present. Once per 30-second segment we solve a single Hungarian assignment with cost
\begin{equation}
C[v,u] = \sum_t \mathrm{CE}\!\bigl(\mathbf{p}_{v,t},\,b^{\,*}_{u,t}\bigr) + \lambda_m\,\bigl(1 - \cos(\bar{\mathbf{e}}_v,\bar{\mathbf{e}}_{v|u})\bigr),
\label{eq:cost}
\end{equation}
where $\mathbf{p}_{v,t}$ is the slot-$v$ pitch logit, $b^{\,*}_{u,t}$ is the target class of voice $u$ at time $t$ (its F0 bin, or the inactive class), $\bar{\mathbf{e}}_v$ is the mean embedding of slot $v$ over frames where any reference voice is voiced, and $\bar{\mathbf{e}}_{v|u}$ is the mean of slot $v$'s embeddings over the frames where voice $u$ is voiced. The second term is an optional tie-break. It cannot separate candidates with identical activity masks, and with the pitch cost summed over a 30-second segment it changes per-voice F1 by less than $10^{-5}$: in a single-seed comparison, pitch-only matching%
 ($\lambda_m{=}0$) gives the same per-voice F1 as the full cost (\cref{app:pitch_ordered}). For padded columns the timbre component is omitted, and the term does not enter the post-matching loss.

\paragraph{Pitch loss.}
Given matched pairs $(v, u)$, the pitch loss is the per-frame cross-entropy over the 361 pitch classes, averaged over \emph{all} aligned slot--voice--frame triples:
\begin{equation}
\mathcal{L}_{\text{pitch}}^{\text{uPIT}}
=
\frac{1}{|\mathcal{F}|} \sum_{(v,u,t)\in\mathcal{F}}\!\!\mathrm{CE}\bigl(\mathbf{p}_{v,t},\,b^{\,*}_{u,t}\bigr),
\label{eq:pitch}
\end{equation}
where $\mathcal{F}$ ranges over every matched $(v,u,t)$ triple, so unvoiced and padded frames supervise the inactive logit rather than being masked out.

\paragraph{Voicing loss.}
The voicing loss is a per-frame binary cross-entropy on the slot voicing logits $a_{v,t}$ against the matched voice's voicing targets $y^{\,*}_{u,t}\in\{0,1\}$:
\begin{equation}
\mathcal{L}_{\text{voicing}}
=
\frac{1}{|\mathcal{V}|} \sum_{(v,u,t)\in\mathcal{V}}\!\!\mathrm{BCE}\bigl(\sigma(a_{v,t}),\,y^{\,*}_{u,t}\bigr),
\label{eq:voicing}
\end{equation}
where $\mathcal{V}$ ranges over all aligned slot--voice--frame triples.

\paragraph{Slot-Batch Contrastive Loss.}
SBCL is an InfoNCE objective whose contrastive unit is the pair of batch item and slot. It acts only on the timbre embedding. Voiced anchor frames and active slots are defined from the \emph{reference} voicing: a frame is voiced when its matched reference voice has $y^{\,*}_{u,t}=1$, a slot is active when at least one of its frames is voiced, and padded voices are never active. Let $\bar{\mathbf{e}}_k$ denote the mean embedding over the voiced frames of active slot $k$, re-normalized to unit length. For each voiced anchor frame $i$ with embedding $\mathbf{e}_i$, the score against $\bar{\mathbf{e}}_k$ at temperature $\tau=0.1$ is $s_{ik} = \langle \mathbf{e}_i,\,\bar{\mathbf{e}}_k\rangle / \tau$, and the positive key is always the anchor's own slot mean $\bar{\mathbf{e}}_{k(i)}$. Two variants differ only in the negative pool $\mathcal{P}$.

The \emph{cross-batch} pool $\mathcal{P}=\mathcal{A}^{\text{xb}}$ contains every active slot in the current minibatch, including slots from unrelated recordings. The \emph{in-segment} pool $\mathcal{P}=\mathcal{A}^{\text{seg}}(i)$ restricts negatives to the same input segment. For each pool, the loss is
\begin{equation}
\mathcal{L}^{\mathcal{P}}_{\mathrm{SBCL}}
=-\frac{1}{|\mathcal{N}|}\sum_{i \in \mathcal{N}}
\log\frac{\exp s_{i,k(i)}}{\sum_{j \in \mathcal{P}} \exp s_{ij}},
\label{eq:sbcl}
\end{equation}
where $\mathcal{N}$ ranges over voiced anchors. The default \emph{combined SBCL} sums the two variants, $\mathcal{L}_{\mathrm{SBCL}} = \mathcal{L}^{\text{seg}}_{\mathrm{SBCL}} + \mathcal{L}^{\text{xb}}_{\mathrm{SBCL}}$ (\cref{fig:infonce_method}). The loss itself is a softmax GE2E or prototype loss~\cite{wan2018ge2e,snell2017prototypical}. What differs is the class definition: its classes are the (item, slot) pairs that the uPIT assignment defines, so no singer or voice-type label is used.

\paragraph{Combined objective.}
The total training loss is
$\mathcal{L} = \mathcal{L}_{\text{pitch}}^{\text{uPIT}} + \lambda_{v}\,\mathcal{L}_{\text{voicing}} + \lambda_{t}\,\mathcal{L}_{\mathrm{SBCL}}$
with $\lambda_v=1.0$ and $\lambda_t=0.1$, and the matching weight in \cref{eq:cost} is $\lambda_m=0.5$.

\section{Experiments}\label{sec:experiments}

\subsection{Setup}
A \emph{mixture} is one multi-singer recording, either an original ensemble take or a sum of individual stems from a single song. A \emph{segment} is a 30-second excerpt of a mixture. A mixture yields several segments, and averaging over segments would weight long mixtures more heavily than short ones. Every number below is therefore averaged over mixtures unless stated otherwise.

The main configuration uses a pool of $N=5$ output slots, 30-second audio segments cropped from each mixture, two STFT scales with windows of 4096 and 16384 samples at 44.1\,kHz, and a four-channel input that stacks the two log-magnitude maps with the two wrapped phase-difference maps. We train it with AdamW~\cite{loshchilov2019adamw} and six random seeds and report the mean over seeds with a 95\% confidence interval, using the final epoch of every run. Each slot's predicted pitch trajectory and binary voicing are compared against the stem-level F0 reference of the voice it is Hungarian-matched to, the RMVPE-derived reference of \cref{sec:training_data}, which we call a reference rather than a ground truth.

The jaCappella test split consists of 10 songs withheld at the song level (260 within-song mixtures, 442 segments). No training item derives from these songs, and no checkpoint is selected on them. Cantoria, ACappellaSet, and CSD are present in the training set and are reported as in-domain references rather than as generalization benchmarks. ``Cantoria'' refers to the 154 in-domain within-song mixtures (737 segments) from 14 training songs. The Dagstuhl ChoirSet, scored against its manual F0 reference, and MedleyVox, with unseen songs and singers, are disjoint held-out material. The model has 19.0 million parameters.

\subsection{Voice Identity Assignment at Test Time}
For evaluation only, we Hungarian-match each segment's slot output against the reference voices using the cost of \cref{eq:cost}, and compute per-voice F1 against the matched stems. At deployment, slot identities are assigned without references using their timbre embeddings, and \cref{sec:results} shows that this recovers the oracle per-voice F1 to within $0.010$. The Hungarian assignment is a small $V_{\max}{\times}V_{\max}$ problem of negligible cost. For long-form transcription we additionally consider a cross-segment stitching pass that Hungarian re-assigns slots between consecutive segments by their per-slot mean timbre embeddings. All main numbers are reported without it, and \cref{app:deploy} examines its effect.

\subsection{Metrics}
The primary measure is per-voice pitch F1 at a 50-cent tolerance following the mir\_eval multi-pitch protocol~\cite{raffel2014mireval,bay2009evaluation}. We report per-voice voicing F1 in parallel as a per-frame binary active-or-inactive classification. To isolate the regime where pitch-only assignment fails, we also report a crossover-region pitch F1 restricted to frames where two reference voices fall within one semitone. For long-form stability, we report a per-song voice swap rate: the fraction of consecutive segment pairs whose Hungarian slot-to-voice assignment changes.

\begin{table*}[!t]
\centering
\setlength{\tabcolsep}{2pt}
\resizebox{\textwidth}{!}{%
\begin{tabular}{@{}lcccccccccccc@{}}
\toprule
\multirow{2}{*}{Model} & \multicolumn{4}{c}{jaCappella test} & \multicolumn{4}{c}{Cantoria} & \multicolumn{4}{c}{ACappellaSet} \\
\cmidrule(lr){2-5} \cmidrule(lr){6-9} \cmidrule(lr){10-13}
 & Pitch $\uparrow$ & Voicing $\uparrow$ & Crossover $\uparrow$ & Swap $\downarrow$ & Pitch $\uparrow$ & Voicing $\uparrow$ & Crossover $\uparrow$ & Swap $\downarrow$ & Pitch $\uparrow$ & Voicing $\uparrow$ & Crossover $\uparrow$ & Swap $\downarrow$ \\
\midrule
\multicolumn{13}{@{}l}{\emph{Unordered multi-pitch estimation (set F1)}} \\
HCQT + CNN Late/Deep & $.934$\ci{.002} & --- & --- & --- & $.939$\ci{.001} & --- & --- & --- & $.897$\ci{.002} & --- & --- & --- \\
M0TET (slots pooled) & $\mathbf{.936}$\ci{.006} & --- & --- & --- & $\mathbf{.957}$\ci{.002} & --- & --- & --- & $\mathbf{.926}$\ci{.004} & --- & --- & --- \\
\midrule
\multicolumn{13}{@{}l}{\emph{Fixed-role assignment}} \\
VoasCNN & $.583$\ci{.008} & $.810$\ci{.004} & $.545$\ci{.011} & --- & $.672$\ci{.008} & $.831$\ci{.005} & $.561$\ci{.013} & --- & $.484$\ci{.006} & $.762$\ci{.003} & $.448$\ci{.008} & --- \\
VoasCLSTM & $.650$\ci{.009} & $.795$\ci{.006} & $.523$\ci{.011} & --- & $.770$\ci{.007} & $.853$\ci{.005} & $.514$\ci{.016} & --- & $.568$\ci{.006} & $.721$\ci{.005} & $.457$\ci{.008} & --- \\
\midrule
\multicolumn{13}{@{}l}{\emph{Separation + F0}} \\
TF-GridNet + RMVPE & $.814$\ci{.007} & $.893$\ci{.003} & $\mathbf{.765}$\ci{.009} & $.385$\ci{.036} & $.830$\ci{.009} & $.881$\ci{.008} & $.736$\ci{.010} & $.330$\ci{.032} & $.800$\ci{.005} & $.882$\ci{.003} & $.672$\ci{.007} & $.528$\ci{.017} \\
\midrule
M0TET & $.850$\ci{.010} & $\mathbf{.932}$\ci{.009} & $.729$\ci{.015} & $\mathbf{.051}$\ci{.009} & $.932$\ci{.004} & $\mathbf{.972}$\ci{.004} & $\mathbf{.749}$\ci{.010} & $\mathbf{.027}$\ci{.026} & $.871$\ci{.006} & $\mathbf{.936}$\ci{.004} & $\mathbf{.725}$\ci{.009} & $\mathbf{.058}$\ci{.013} \\
\bottomrule
\end{tabular}%
}
\par\smallskip
\caption{Pitch estimation on the jaCappella test split, Cantoria, and ACappellaSet against a shared RMVPE-derived reference, averaged over mixtures. M0TET is the mean over six seeds with the 95\% confidence interval after $\pm$, and other rows give the standard error. The unordered rows score the set of pitches without voice attribution, with M0TET's slots pooled into one set. --- marks a metric that does not apply to that system.}
\label{tab:overall}
\end{table*}

\subsection{Training Data and Augmentation}
\label{sec:training_data}
The training dataset consists of 4{,}456 multilingual vocal-ensemble entries totaling approximately 150 hours, drawn from jaCappella~\cite{yoshii2023jacappella}, ACappellaSet~\cite{pan2025acappellaset}, Korean Multi-Singer~\cite{aihub2021multisinger}, Cantoria~\cite{cuesta2022cantoria}, and the Choral Singing Dataset~\cite{cuesta2018csd}. It combines within-song and cross-song synthetic mixtures of two to five parts with monophonic solo entries that teach the slot pool to deactivate unused slots. Stem-aligned per-voice F0 references are extracted by RMVPE~\cite{wei2023rmvpe} on each isolated stem before mixing. Ablations that replace RMVPE with PYIN~\cite{mauch2014pyin} or CREPE~\cite{kim2018crepe} at this data-processing stage are reported in \cref{app:f0target}. All three settings are evaluated against a common RMVPE-aligned reference. Table~\ref{tab:data} lists the full composition.

\begin{table}[t]
\centering
\small
\setlength{\tabcolsep}{4pt}
\begin{tabular}{@{}lccc@{}}
\toprule
Dataset & Parts & Entries & Duration \\
\midrule
\multicolumn{4}{@{}l}{\emph{Synthetic mixtures from stems}} \\
jaCappella          & 2--5 & 2{,}021 & 34h \\
ACappellaSet        & 2--4 & 766     & 31h \\
Korean Multi-Singer & 2--5 & 929     & 54h \\
Cantoria            & 2--4 & 154     & 7h  \\
CSD                 & 4    & 3       & $<$1h \\
\midrule
\multicolumn{4}{@{}l}{\emph{Monophonic solo entries}} \\
jaCappella          & 1 & 150 & 3h  \\
ACappellaSet        & 1 & 177 & 8h  \\
Korean Multi-Singer & 1 & 200 & 12h \\
Cantoria            & 1 & 56  & 2h  \\
\midrule
\textbf{Total} & & \textbf{4{,}456} & $\sim$\textbf{150h} \\
\bottomrule
\end{tabular}
\caption{Training dataset. No row contains material from the 10 jaCappella test songs.}
\label{tab:data}
\end{table}

Three audio-level augmentations are applied per batch. A random loudness gain is drawn uniformly between minus six and plus six decibels. Synthetic room reverberation is applied with probability one half by convolving the mixture with a random room impulse response whose RT60 is drawn uniformly between 0.1 and 0.8 seconds. A pitch shift of up to two semitones in either direction is applied with the same probability, and it shifts the audio and the per-voice F0 references jointly.

\section{Main Results}\label{sec:results}

\subsection{Per-Voice Pitch Accuracy}
\begin{figure*}[t]
\centering
\includegraphics[width=\textwidth]{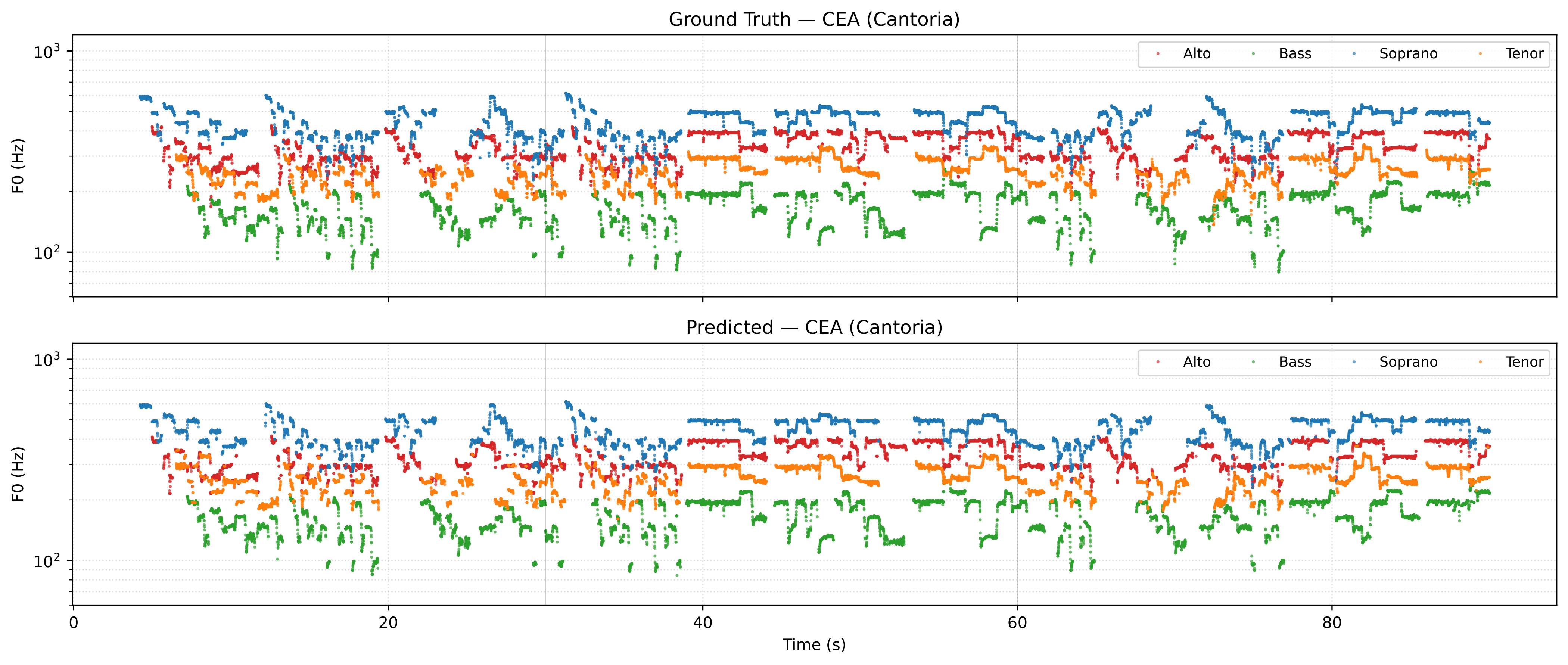}
\caption{Per-voice F0 on the four-voice Cantoria song CEA, three consecutive 30\,s segments with per-segment oracle assignment (pitch F1 $.922$). Grey lines mark segment boundaries.}
\label{fig:longform}
\end{figure*}

\cref{tab:overall} shows that M0TET gives the highest per-voice pitch F1 of all voice-attributing systems on the three datasets and the highest crossover-region F1 on all but jaCappella, with a low swap rate across consecutive segments. The fixed-role assigners VoasCNN and VoasCLSTM~\cite{cuesta2022voiceassign} are the directly comparable baselines, since they also output one pitch track per voice, and they receive the true voice count and their best detection threshold on each test set. They fall well below M0TET on every dataset, most of all on five-voice jaCappella mixtures that a four-part output cannot represent. A separation cascade, which separates the mixture with a five-output TF-GridNet~\cite{wang2023tfgridnet} trained on the training songs and runs RMVPE on each estimate, is the strongest baseline and reaches a higher crossover-region F1 on jaCappella, but it stays below M0TET in pitch F1, swaps its outputs between segments far more often, and runs about ten times slower. Scored as an unordered set, with its slots pooled and no threshold tuning, M0TET also exceeds the unordered estimator, which is given its best detection threshold. \cref{fig:longform} shows the per-voice trajectories that M0TET produces on a two-minute four-voice Cantoria song.

On held-out material, M0TET leads on the Dagstuhl ChoirSet (\cref{tab:dagstuhl}), scored against its own manual F0 reference, and on MedleyVox duets (\cref{tab:medleyvox}), whose songs and singers are absent from training, with the largest margin on crossover frames. On the MedleyVox main-vs.-rest mixtures of three to five voices, M0TET and VoasCLSTM are tied within their intervals, although VoasCLSTM receives the true voice count and its best threshold on that set.

\begin{table}[!t]
\centering
\setlength{\tabcolsep}{4pt}
{\small
\begin{tabular}{@{}lcc@{}}
\toprule
Model & Pitch $\uparrow$ & Crossover $\uparrow$ \\
\midrule
TF-GridNet + RMVPE & $.681$\ci{.011} & $.712$\ci{.046} \\
VoasCNN & $.653$\ci{.017} & $.656$\ci{.020} \\
VoasCLSTM & $.746$\ci{.011} & $.649$\ci{.027} \\
M0TET & $\mathbf{.813}$\ci{.014} & $\mathbf{.808}$\ci{.027} \\
\bottomrule
\end{tabular}%
}
\caption{Per-voice pitch F1 and crossover-region F1 on Dagstuhl ChoirSet.}
\label{tab:dagstuhl}
\end{table}

\begin{table}[!t]
\centering
\setlength{\tabcolsep}{3pt}
{\small
\begin{tabular}{@{}lcccc@{}}
\toprule
 & \multicolumn{2}{c}{MedleyVox duet} & \multicolumn{2}{c}{MedleyVox main vs.\ rest} \\
\cmidrule(lr){2-3}\cmidrule(lr){4-5}
Model & Pitch $\uparrow$ & Crossover $\uparrow$ & Pitch $\uparrow$ & Crossover $\uparrow$ \\
\midrule
VoasCNN & $.696$\ci{.013} & $.492$\ci{.031} & $.565$\ci{.021} & $.561$\ci{.026} \\
VoasCLSTM & $.760$\ci{.012} & $.492$\ci{.033} & $\mathbf{.615}$\ci{.022} & $\mathbf{.607}$\ci{.027} \\
M0TET & $\mathbf{.808}$\ci{.031} & $\mathbf{.560}$\ci{.022} & $.606$\ci{.014} & $.604$\ci{.012} \\
\bottomrule
\end{tabular}%
}
\caption{Per-voice pitch F1 and crossover-region F1 on MedleyVox. In main vs.\ rest, each singer is scored as a separate voice.}
\label{tab:medleyvox}
\end{table}

\subsection{Voice Tracking without References}
\label{sec:reffree}
The per-voice F1 numbers in \cref{tab:overall} use an oracle per-segment Hungarian assignment against the reference voices, which is standard but unavailable at deployment. We also report the reference-free variant used in practice: an offline procedure that clusters the voiced per-slot timbre embeddings of a whole song into $V$ groups by spherical $k$-means and assigns each segment's slots to those identities by timbre, with a single global permutation to the reference voices applied only for scoring. This offline clustering, which uses the whole recording and a known $V$, matches the oracle within $0.002$--$0.010$ pitch F1 with tracking purity between $0.965$ and $0.996$ (\cref{tab:deploy_main}), so the per-voice metric is not a Hungarian-assignment artifact. The voice count itself can be estimated from the slot voicing, exactly for $97$--$100\%$ of mixtures. A length control on Cantoria and a comparison of raw-slot, stitching, and offline clustering are in \cref{app:deploy}.

\begin{table}[t]
\centering
\small
\setlength{\tabcolsep}{1pt}
{\small%
\begin{tabular}{@{}lccc@{}}
\toprule
Per-voice pitch F1 & jaCappella & Cantoria & ACappellaSet  \\
\midrule
Oracle (per segment) & $.850$\ci{.010} & $.925$\ci{.005} & $.868$\ci{.006}  \\
Reference-free ($k$-means) & $.848$\ci{.010} & $.921$\ci{.009} & $.859$\ci{.009}  \\
Tracking purity & $.965$\ci{.005} & $.996$\ci{.004} & $.975$\ci{.006}  \\
\bottomrule
\end{tabular}%
}

\caption{Reference-free versus oracle assignment, mean over six seeds. All rows are averaged over segments.}
\label{tab:deploy_main}
\end{table}

\subsection{Voice Type and Singer in the Slot Embeddings}
\label{sec:voice_reid}

\begin{figure*}[!t]
\centering
\includegraphics[width=1\textwidth]{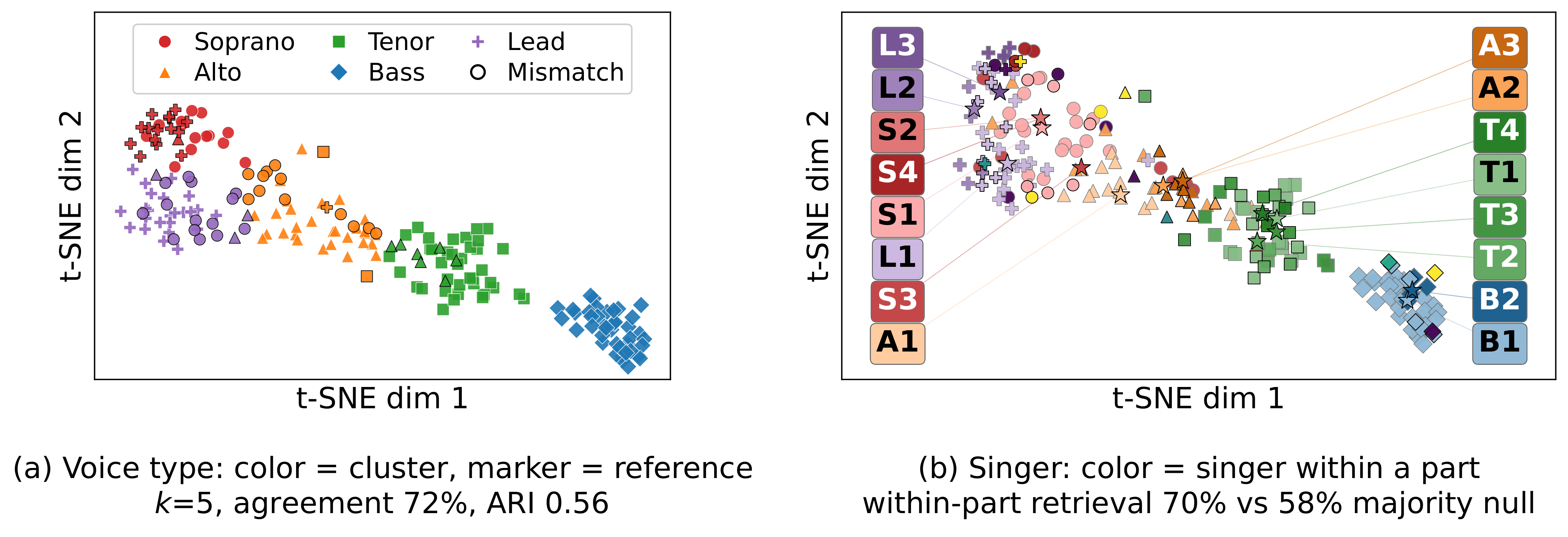}
\caption{Label-free structure of the slot timbre embeddings of one M0TET seed, on 200 jaCappella solo recordings from 16 singers in one shared t-SNE. \textbf{(a)} Voice-type classification using $k$-means clustering. \textbf{(b)} Singer identification using within-part nearest-neighbor retrieval. Colors indicate voice types, with different shades representing individual singers within each part. Stars mark singer-wise median positions, with labels indicating voice type and singer index.}
\label{fig:satb_align}
\end{figure*}

\noindent\textbf{Voice-Type Structure.}
Beyond per-voice pitch estimation, M0TET learns timbre embeddings that exhibit voice-type and singer-discriminative structure without explicit identity supervision. We evaluate these representations on 56 Cantoria, 200 jaCappella, and 173 ACappellaSet solo recordings, all from the training dataset except 50 jaCappella recordings from the test songs. As shown in \cref{fig:satb_align}, $k$-means clustering of the 64-dimensional embeddings aligns with reference voice types (ARI $0.56$, $72\%$ accuracy), whereas grouping recordings by their output slot index gives chance-level agreement (ARI $0.00$), since slots carry no fixed role. However, singer-level clustering only marginally outperforms a voice-type-only baseline, suggesting that the embeddings capture voice-type structure more reliably than individual singer identity. Detailed statistical analyses are provided in \cref{app:cluster_protocol}.

\par\noindent\textbf{Cross-Recording Voice Retrieval.}
We further evaluate cross-recording retrieval, in which embeddings from different recordings are compared to identify matching voice types or singers. Voice-type retrieval achieves top-1 accuracies of $0.964$, $0.750$, and $0.809$ on Cantoria, jaCappella, and ACappellaSet, respectively. For singer retrieval, M0TET achieves $0.535$ top-1 accuracy across 16 jaCappella singers. To account for the association between singer identity and voice type, we additionally evaluate retrieval within each vocal part, obtaining $0.695$ accuracy compared with $0.580$ for always predicting the most frequent singer of each part. These results indicate that the embeddings contain singer-discriminative information beyond voice-type differences, although the evaluation involves singers represented in the training dataset. Additional unseen-dataset and held-out-song analyses are reported in \cref{app:unseen_corpus,app:song_holdout}.

\subsection{Unseen Singers}
\label{sec:heldout}
To evaluate generalization to unseen singers, we retrain M0TET with the same setting as the main model while excluding five jaCappella singers from all training mixtures and solo recordings. We evaluate the resulting model on a singer-retrieval benchmark comprising 200 jaCappella recordings (\cref{tab:heldout_main}). For the 28 queries corresponding to excluded singers, top-1 retrieval accuracy reaches $28.6\%$, compared with a chance level of $2.7\%$. Under the cross-genre evaluation setting, accuracy reaches $14.3\%$, compared with a chance level of $1.3\%$. Voice-type retrieval for the unseen singers reaches $82.1\%$, above that of the seen singers. With five singers withheld, voice-type retrieval accuracy reaches $89.3\%$, $77.0\%$, and $75.1\%$ on Cantoria, jaCappella, and ACappellaSet, respectively. The limited number of unseen-singer queries precludes a comprehensive assessment of generalization.

\subsection{Pop Ensembles beyond SATB}
\label{sec:korean_pop}
To evaluate M0TET on non-SATB configurations, we construct a song-disjoint evaluation set from the Korean Multi-Singer dataset. The evaluation set comprises 50 within-song mixtures from 50 held-out songs performed by 18 singers, covering ballad, R\&B, rock-pop, and trot genres with two to five simultaneous voices. The songs are unseen, but the singers appear in training. M0TET achieves an overall per-voice pitch F1 of $0.548$ (\cref{tab:korean_pop}), with the highest performance on two-voice mixtures. However, the performance decreases as the number of simultaneous voices increases, reaching approximately $0.35$ for four- and five-voice mixtures, indicating that accurate voice attribution remains challenging in dense pop ensembles.

\begin{table}[!t]
\centering
\setlength{\tabcolsep}{3pt}
{\small
\begin{tabular}{@{}ccccc@{}}
\toprule
\#voices & \#segments & Pitch F1 $\uparrow$ & Voicing F1 $\uparrow$ & Crossover F1 $\uparrow$ \\
\midrule
2   & 121 & \textbf{.712} & \textbf{.880} & \textbf{.793} \\
3   & 133 & .483 & .676 & .524 \\
4   & 52  & .359 & .531 & .392 \\
5   & 6   & .338 & .503 & .352 \\
\midrule
All & 312 & .548 & .728 & .568 \\
\bottomrule
\end{tabular}%
}
\caption{Unseen-song Korean-pop ensemble evaluation, mean over six seeds. All columns are averaged over segments.}
\label{tab:korean_pop}
\end{table}

\begin{table}[!t]
\centering
\setlength{\tabcolsep}{3.5pt}
{\small
\begin{tabular}{@{}lcccc@{}}
\toprule
Query group & Queries & Top-1 $\uparrow$ & \begin{tabular}[b]{@{}c@{}}Cross-\\genre $\uparrow$\end{tabular} & \begin{tabular}[b]{@{}c@{}}Voice-\\type $\uparrow$\end{tabular} \\
\midrule
Unseen singers (5/16) & 28 & .286 & .143 & .821 \\
Seen, held-out songs (11/16) & 172 & .558 & .424 & .762 \\
\midrule
Chance (unseen) & --- & .027 & .013 & .200 \\
\bottomrule
\end{tabular}%
}
\caption{Top-1 retrieval accuracy for unseen singers on the jaCappella singer probe, with five singers excluded from training. Voice-type: top-1 voice-part retrieval on the same recordings.}
\label{tab:heldout_main}
\end{table}

\section{Limitations}\label{sec:discussion}

M0TET is bounded by its training distribution. It degrades on dense same-voice-type stacks, estimates F0 rather than separated audio, and rests on 28 unseen-singer queries from one dataset. The reference-free procedure is offline and uses the whole recording. ``Label-free'' excludes only voice-type and singer-ID labels, since stem-level F0 supervision remains necessary, and the evaluation references are themselves model-derived except on Dagstuhl. SBCL can also create false negatives when one singer appears in several batch items.

\section{Conclusion}\label{sec:conclusion}

We presented M0TET, a role-agnostic model for vocal ensemble multi-pitch estimation. M0TET uses a multi-scale PQ-STFT input, $N$-slot uPIT prediction, and SBCL to preserve per-voice attribution without voice-type or singer-ID labels. As a result, M0TET achieves the highest per-voice pitch F1 among voice-attributing systems on three a cappella datasets, and its reference-free slot clustering performs close to the oracle assignment. M0TET also applies to unseen Korean-pop ensembles outside the SATB setting, and its slot embeddings group recordings by voice type and by singer although neither label is used in training. In future work, we plan to extend M0TET to vocal ensemble source separation.

\section*{Acknowledgements}
This research was supported by the Basic Science Research Program through the National Research Foundation of Korea (NRF) funded by the Ministry of Education (\mbox{RS-2025-25422688}), and an IITP grant funded by the Korean Government (MSIT) (No.\ \mbox{RS-2020-II201361}, Artificial Intelligence Graduate School Program, Yonsei University).

\bibliography{references}

\clearpage
\appendix
\crefalias{section}{appendix}
\setcounter{secnumdepth}{1}
\setcounter{table}{0}\renewcommand{\thetable}{S\arabic{table}}
\setcounter{figure}{0}\renewcommand{\thefigure}{S\arabic{figure}}
\section*{Appendix}

\section{Slot Assignment: Sorting, Hungarian, and the Timbre Term}
\label{app:pitch_ordered}
A simpler alternative to Hungarian matching is to sort slots by mean predicted pitch and align them against similarly sorted reference voices. Our matching cost changes two things at once relative to this baseline, replacing the sort by an optimal assignment and adding an embedding term to that assignment, so Table~\ref{tab:pitch_ordered} evaluates the two steps separately under the main RMVPE configuration.

Moving from pitch sorting to a pitch-only Hungarian assignment ($\lambda_m=0$) accounts for essentially the entire gain on jaCappella in both overall and crossover-region pitch F1, while on Cantoria pitch sorting is already within $0.001$ of it. Adding the embedding term at $\lambda_m=0.5$ then changes both datasets by less than $10^{-5}$, because the pitch cross-entropy accumulated over a 30\,s segment dominates the assignment and exact ties are rare. The timbre term in the matching cost is therefore not what produces the improvement over sorting. We keep it as a principled tie-break that costs nothing at matching time, but the evidence for the timbre embedding lies in reference-free deployment (Appendix~\ref{app:deploy}) and in the retrieval probes of Section~\ref{sec:voice_reid}, not in this assignment cost.

The pitch-sort reference row instead bounds any framewise sorting policy rather than measuring the timbre effect. Sorting the reference F0 values themselves falls well short on jaCappella and collapses on Cantoria, since the 2- and 3-voice Cantoria subset mixtures contain many frames where only some voices are active and pitch-sort scrambles slot indices outside the explicit crossover regions. Even with perfect pitch detection, framewise sorting is capped at frames where the active pitches do not match the reference ordering, a ceiling that slot assignment avoids.

\begin{table}[!htbp]
\centering
\setlength{\tabcolsep}{4pt}
\small
\begin{tabular}{@{}lcccc@{}}
\toprule
& \multicolumn{2}{c}{jaCappella} & \multicolumn{2}{c}{Cantoria}  \\
\cmidrule(lr){2-3}\cmidrule(lr){4-5}
& Overall & Crossover & Overall & Crossover  \\
\midrule
Pitch-sort reference & .770 & .787 & .359 & .584 \\
Pitch sorting & .844 & .712 & .931 & .815  \\
Hungarian, $\lambda_m{=}0$ & .864 & .748 & .932 & .815  \\
\quad $+$ timbre, $\lambda_m{=}0.5$ & .864 & .748 & .932 & .815  \\
\bottomrule
\end{tabular}
\caption{Slot-assignment policies under the main RMVPE configuration, separating the move from sorting to Hungarian matching from the addition of the timbre term. ``Pitch-sort reference'' sorts the reference per-frame F0 values directly. The improvement is primarily attributable to the Hungarian step, and the timbre term leaves it unchanged to within $10^{-5}$.}
\label{tab:pitch_ordered}
\end{table}

\section{Input Representation}
\label{app:input_ablation}

\subsection{PQ-STFT Construction}
\label{app:pqstft_construction}
At each scale $r \in \{1,\ldots,R\}$, we compute an STFT of the mixture at 44.1\,kHz with window length $N_r$ samples and a shared hop of 256 samples. The complex STFT $\tilde{X}_r[t,\omega]$ is re-indexed onto a fixed 20-cent equal-tempered pitch grid $F_p$ of 360 bin centers from C1 at 32.7\,Hz up to 2069\,Hz, with C7 at 2093\,Hz as the upper grid boundary. The range spans six octaves and covers the vocal fundamental range from bass through soprano with margin. The re-indexing uses nearest-DFT-bin assignment: let $\omega(k)$ denote the DFT bin nearest to pitch center $k$, so that $X_r[t,k] = \tilde{X}_r[t,\omega(k)]$ is the re-indexed complex spectrogram for $k \in \{1,\ldots,F_p\}$. In the main configuration, we use two scales with $N_r \in \{4096,16384\}$, corresponding to effective analysis windows of 93\,ms and 371\,ms at 44.1\,kHz.

For each scale we form a two-channel feature stacking the log-magnitude with the wrapped phase difference $D_r[t,k]$ of Equation~\ref{eq:phase_diff},
\begin{equation}
\mathbf{F}_r[t,k] \;=\; \Bigl[\,\log\bigl(1 + |X_r[t,k]|\bigr),\ D_r[t,k]\,\Bigr],
\label{eq:phase_feature}
\end{equation}
and the encoder input is the concatenation across scales,
\begin{equation}
\mathbf{F}[t,k] \;=\; \bigl[\,\mathbf{F}_1[t,k],\ \ldots,\ \mathbf{F}_R[t,k]\,\bigr] \in \mathbb{R}^{2R},
\label{eq:multiscale_input}
\end{equation}
which the main configuration instantiates with two scales, yielding the 4-channel input of shape $T \times F_p \times 4$.

We use an STFT-based input rather than the HCQT, following the work of \citet{koh2026revisiting}, which shows under a matched model that STFT inputs outperform the HCQT for vocal-ensemble multi-pitch estimation. The STFT is also far cheaper to extract. Extracting an HCQT with six harmonics for one epoch over the training pool takes roughly $100$ minutes on a single node, dominated by the log-frequency filterbank at each harmonic, whereas the two-scale PQ-STFT extraction takes about $4$ minutes, roughly a $25\times$ speedup. Due to per-epoch re-augmentation, features cannot be cached, and this cost is paid every epoch of training and every full pass at deployment.

\section{F0 Targets}
\label{app:f0target}
The training pool and protocol of the main model are kept fixed and only the F0 target is replaced, by PYIN~\cite{mauch2014pyin} or CREPE~\cite{kim2018crepe} run on the same isolated stems. All rows are scored against the shared RMVPE-derived reference of Table~\ref{tab:overall}, and Table~\ref{tab:dagstuhl_f0} adds the held-out Dagstuhl ChoirSet with its independent manual reference.

\begin{table}[!htbp]
\centering
\small
\setlength{\tabcolsep}{3pt}
\begin{tabular}{@{}lcccccc@{}}
\toprule
& \multicolumn{3}{c}{jaCappella test} & \multicolumn{3}{c}{Cantoria} \\
\cmidrule(lr){2-4}\cmidrule(lr){5-7}
F0 target & Pitch & Voicing & Swap & Pitch & Voicing & Swap \\
\midrule
PYIN  & .823 & .923 & .060 & .901 & .965 & .002 \\
CREPE & .834 & .913 & .038 & .905 & .941 & .004 \\
RMVPE & .850 & .932 & .051 & .932 & .972 & .027 \\
\bottomrule
\end{tabular}
\caption{F0-target ablation: per-voice pitch F1, voicing F1, and swap rate, averaged over mixtures, with every row scored against the same RMVPE-derived reference.}
\label{tab:f0target}
\end{table}

The F0-target rows of Table~\ref{tab:f0target} share the same training pool, song split, and protocol and differ only in the F0 target, giving a controlled comparison scored against one shared reference. Because that reference is itself RMVPE-derived, the on-dataset ranking may reflect target--reference alignment as much as target quality. We therefore also evaluate the three targets on the Dagstuhl ChoirSet, scored against its own manual F0 reference, independent of RMVPE, PYIN, and CREPE (Table~\ref{tab:dagstuhl_f0}).

\begin{table}[!htbp]
\centering
\small
\begin{tabular}{@{}lc@{}}
\toprule
F0 target & Dagstuhl per-voice pitch F1 $\uparrow$ \\
\midrule
PYIN  & $0.784$ \\
CREPE & $0.796$ \\
RMVPE & $0.813$ \\
\bottomrule
\end{tabular}
\caption{Per-voice pitch F1 on the held-out Dagstuhl ChoirSet, scored against its independent manual larynx-microphone F0 reference.}
\label{tab:dagstuhl_f0}
\end{table}

\section{Implementation Details}
\label{app:impl}

\paragraph{Encoder.}
12 Conformer blocks with rotary positional encoding, a model dimension $d_{\text{model}}$ of 256, 4 attention heads, an FFN dimension $d_{\text{ff}}$ of 1024, depthwise convolution kernel size 31, and dropout 0.1.
The Conv2D pre-net consists of two $3{\times}3$ convolutions with 32 and 64 channels respectively, followed by a $1{\times}1$ projection to a single channel.
The pitch axis is then projected linearly to $d_{\text{model}}$ and layer-normalized.

\paragraph{Slot head.}
A two-layer MLP maps the encoder output of shape $T{\times}d_{\text{model}}$ to $T{\times}V_{\max}{\times}(K{+}2{+}D)$, where $V_{\max}$ is 5, $K$ is 360, and $D$ is 64.
Timbre embeddings are L2-normalized before being used in the InfoNCE loss.

\paragraph{Loss weights.}
The voicing weight $\lambda_v$ is $1.0$, the timbre weight $\lambda_t$ is $0.1$, the timbre cost weight $\lambda_m$ in Hungarian matching is $0.5$, and the InfoNCE temperature $\tau$ is $0.1$.

\paragraph{Optimization.}
We train with AdamW~\cite{loshchilov2019adamw} using a learning rate of $10^{-3}$, weight decay of $10^{-4}$, a 5-epoch linear warmup, gradient clipping at 1.0, and mixed precision. Training runs for 100 epochs on two GPUs with distributed data parallelism, and we use the final epoch.

\paragraph{Augmentation.}
Training uses 30-s segments with on-the-fly loudness, pitch-shift, and reverberation augmentation. Loudness is varied by $\pm6$ dB, pitch is shifted by up to $\pm2$ semitones, and reverberation uses random room impulse responses with RT60 between $0.1$ and $0.8$ s. Pitch shifts are applied jointly to the audio and F0 targets.

\section{Details of Slot-Batch Contrastive Learning}
\label{app:sbcl}

\paragraph{In-segment negatives in the combined loss.}
The default combined SBCL sums the in-segment and cross-batch losses, $\mathcal{L}_{\mathrm{SBCL}} = \mathcal{L}^{\text{seg}}_{\mathrm{SBCL}} + \mathcal{L}^{\text{xb}}_{\mathrm{SBCL}}$. Since the cross-batch pool $\mathcal{A}^{\text{xb}}$ also contains the anchor's own segment, in-segment negatives contribute to both terms. The combined objective is therefore a sum of two overlapping InfoNCE losses that upweights in-segment negatives relative to cross-recording negatives, rather than a sum over disjoint negative pools.

\paragraph{SBCL as slot-structured InfoNCE.}
SBCL uses the InfoNCE form as a discriminative slot-classification objective, not as an estimator of mutual information.
For an anchor voiced frame embedding
$\mathbf{z}=\mathbf{e}_{b,v,t}$,
the positive key is the same-slot mean
$\mathbf{c}^{+}=\bar{\mathbf{e}}_{b,v}$,
and the candidate key set is
\[
\mathcal{C}
=
\{\bar{\mathbf{e}}_{b',v'} : (b',v')\in\mathcal{P}\}.
\]
The per-anchor loss can be written as
\begin{equation}
\ell_{\mathrm{SBCL}}(\mathbf{z})
=
-\log
\frac{
\exp(\langle \mathbf{z}, \mathbf{c}^{+}\rangle/\tau)
}{
\sum_{\mathbf{c}\in\mathcal{C}}
\exp(\langle \mathbf{z}, \mathbf{c}\rangle/\tau)
}.
\label{eq:sbcl_per_anchor}
\end{equation}
In other words, the InfoNCE classes are active slot means rather than augmented instances.
The full SBCL loss in Equation~\ref{eq:sbcl} is the average of Equation~\ref{eq:sbcl_per_anchor} over every voiced frame of every active slot in the minibatch.

\begin{figure}[!htbp]
\centering
\includegraphics[width=\columnwidth]{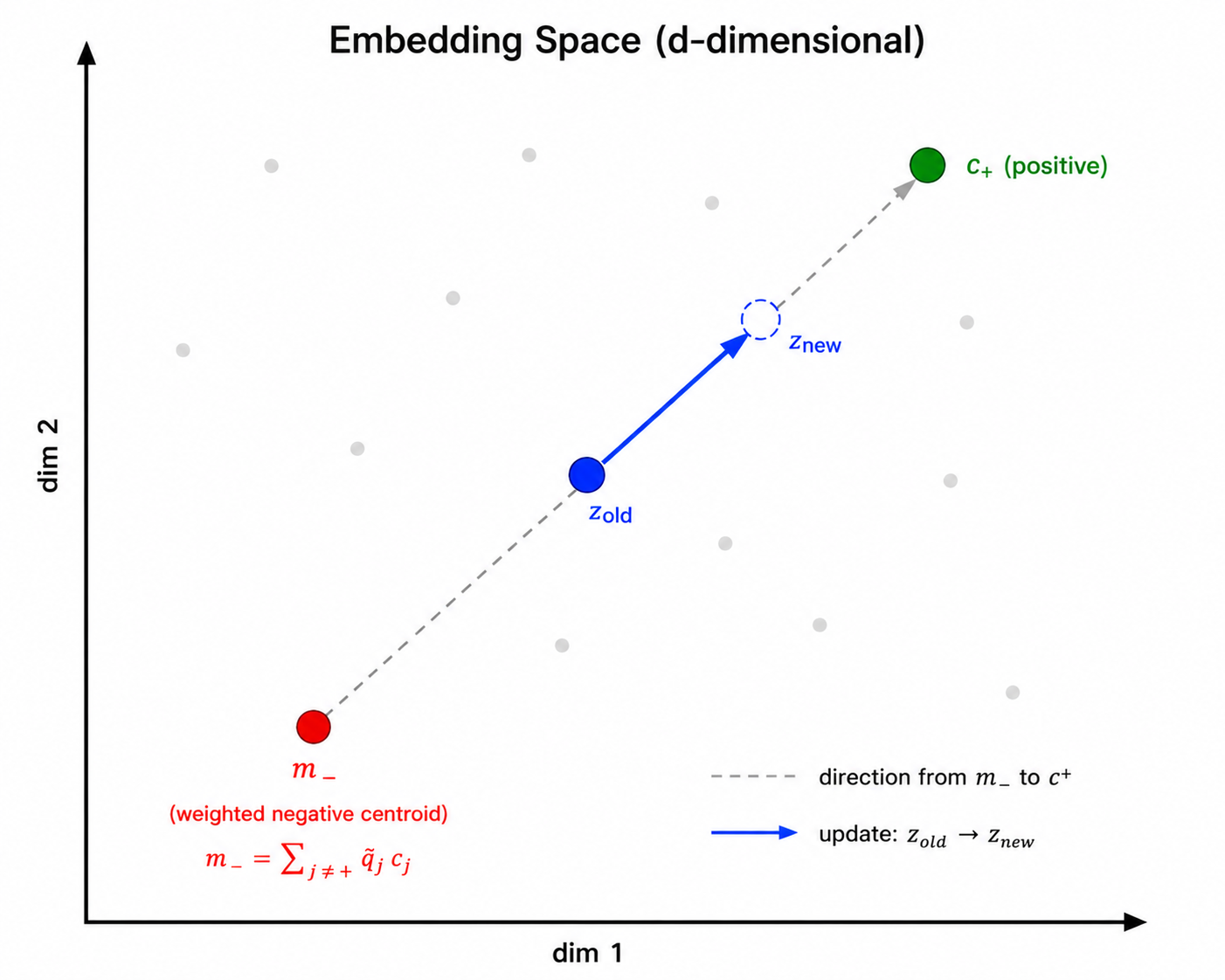}
\caption{One SBCL gradient step. The anchor $\mathbf{z}$ (blue) moves toward its same-slot positive $\mathbf{c}^{+}$ (green) and away from the softmax-weighted centroid of the negatives $\mathbf{m}_{-}$ (red).}
\label{fig:sbcl_gradient}
\end{figure}

\paragraph{Gradient intuition.}
To make the update direction explicit, treat the slot means as fixed keys and let $q_j$ be the softmax probability of key $j$ over all candidates, the positive included,
\[
q_j =
\frac{
\exp(\langle \mathbf{z}, \mathbf{c}_j\rangle/\tau)
}{
\sum_k \exp(\langle \mathbf{z}, \mathbf{c}_k\rangle/\tau)
}.
\]
Write $q_{+}$ for the positive's probability, and define the softmax-weighted centroid of the negative keys by renormalizing over the negatives,
\[
\tilde q_j = \frac{q_j}{1-q_{+}},
\qquad
\mathbf{m}_{-} = \sum_{j\neq +} \tilde q_j\, \mathbf{c}_j .
\]
The gradient of the per-anchor loss with respect to the anchor embedding is then
\begin{equation}
\frac{\partial \ell_{\mathrm{SBCL}}}{\partial \mathbf{z}}
=
\frac{1-q_{+}}{\tau}
\bigl(\mathbf{m}_{-} - \mathbf{c}^{+}\bigr).
\label{eq:sbcl_gradient}
\end{equation}
The gradient-descent update $-\partial \ell_{\mathrm{SBCL}}/\partial \mathbf{z}$ is therefore proportional to $\mathbf{c}^{+} - \mathbf{m}_{-}$: it moves the anchor toward its same-slot mean and directly away from the negative centroid (Figure~\ref{fig:sbcl_gradient}), with the step scaled by $(1-q_{+})/\tau$ and harder negatives (larger $\tilde q_j$) pulling $\mathbf{m}_{-}$ toward themselves.
When the slot means are not detached, additional gradients also flow through the centroid computation, but the same attraction--repulsion picture continues to hold for the anchor.

\paragraph{Negative-pool size.}
The in-segment SBCL variant uses only active slots from the same input segment.
For a segment with $U$ active voices, an anchor has at most $U-1$ negatives.
In contrast, SBCL uses all active slots in the minibatch, giving approximately
\begin{equation}
|\mathcal{A}^{\text{xb}}| - 1 \approx B\bar{U} - 1
\end{equation}
negatives per anchor, where $B$ is the batch size and $\bar{U}$ is the average number of active voices per segment.
With a batch size $B$ of 4 and up to five active slots per item, the candidate set contains up to twenty slot means per anchor, typically ten to twelve at the observed mean polyphony, including voices from unrelated recordings.
The larger and more diverse pool prevents the contrastive task from saturating on the easy voice differences that are already separable within a single mixture.

\paragraph{False negatives.}
SBCL treats every other active slot in the minibatch as a negative. The same singer or a highly similar voice appearing in two batch items would then be treated as a false negative.
We apply no explicit filter for such collisions. The training pool spans multiple datasets and languages, which limits cross-dataset collisions, but the within-dataset collision rate is unquantified.

\paragraph{Comparison with SimCLR and MoCo.}
SBCL inherits the InfoNCE form and the SimCLR-style in-batch negative pool~\cite{chen2020simclr}, but adapts both the positive construction and the contrastive unit to the multi-slot MPE setting.
Unlike SimCLR, SBCL does not form positives from two augmented views of the same input.
Each voiced frame embedding is instead paired with the time-mean embedding of its own slot, which directly matches the structure of the task.
Pulling frame embeddings toward their own slot mean explicitly supervises temporal stability of slot identity within a 30\,s segment, since each output slot should represent one voice consistently across time.
The contrastive unit is also finer-grained than in instance-level in-batch contrast, since SBCL treats every active $(b,v)$ pair as its own unit rather than treating the whole input as a single instance.
Unlike MoCo~\cite{he2020moco}, the negative pool is drawn only from the current minibatch, without a momentum encoder or memory queue.
Whether projection heads or such cross-batch memory mechanisms provide additional gains remains open.

\section{Reference-Free Deployment}
\label{app:deploy}

\paragraph{Three distinct identity mechanisms.} The claim that a voice stays on one slot involves three different procedures, which Table~\ref{tab:identity_mech} separates. The \emph{raw slot index} uses the model output with no post-processing at all: across consecutive segments of a song, the slot that an oracle assignment gives to a voice stays the same $95.8$--$98.3\%$ of the time. \emph{Adjacent-segment stitching} re-orders consecutive segments by timbre similarity and moves at most $1.0\%$ of segments. \emph{Offline global clustering}, the procedure used for the reference-free numbers, jointly clusters all segment-slot embeddings of the whole recording with spherical $k$-means, assuming the voice count $V$ is known, and reaches $0.965$--$0.996$ tracking purity with at most a $0.010$ pitch-F1 gap to the oracle. Only the first is a property of the raw output. The reference-free result should therefore be read as offline identity clustering with known $V$ approaching the reference-based assignment, not as raw slots being self-consistent.

\begin{table}[!htbp]
\centering
\small
\setlength{\tabcolsep}{4pt}
\begin{tabular}{@{}lcc@{}}
\toprule
Mechanism & Needs whole song & Consistency  \\
\midrule
Raw slot index      & no  & $95.8$--$98.3\%$ kept  \\
Adjacent stitching  & no  & $\le 1.0\%$ re-ordered  \\
Offline $k$-means   & yes & $96.5$--$99.6\%$ purity  \\
\bottomrule
\end{tabular}
\caption{Three ways a voice is kept on one track, from raw output to offline clustering, as ranges over the three datasets of six-seed means.}
\label{tab:identity_mech}
\end{table}

\paragraph{Tracking purity and song length.} A tracking metric can look high simply because the mixtures are too short to permit a swap, so we control for song length on Cantoria, which averages about five 30-second segments per mixture and is the only dataset here where long-form tracking is exercised. Restricting to mixtures of at least six segments, three minutes or more, leaves purity at $0.975$ over 66 mixtures against $0.979$ over all 154, and the reading is stable at the thresholds in between, $0.970$ at two segments and $0.975$ at four. Purity therefore does not decay as a song grows longer. What does lower it is polyphony rather than length, from $1.000$ on two-voice mixtures to $0.882$ on four-voice ones at the six-segment threshold. This control cannot be run on the jaCappella test split, where no mixture exceeds two segments, so it rests on Cantoria alone.

\begin{figure*}[!htbp]
\centering
\includegraphics[width=\textwidth]{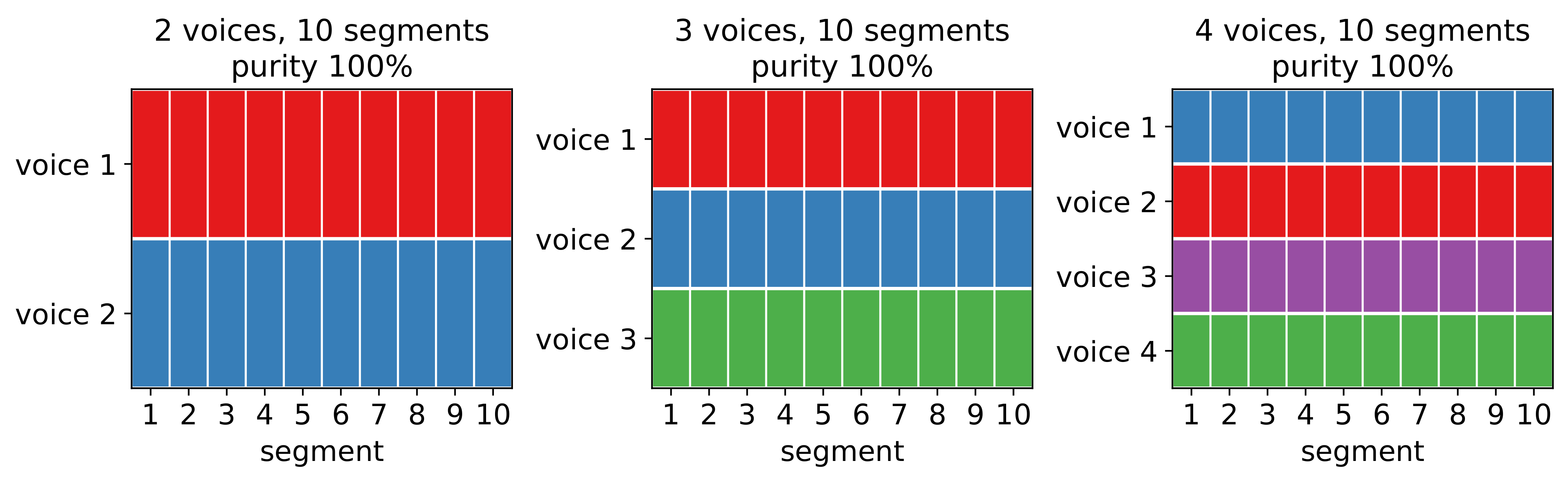}
\caption{Reference-free identity tracking on the longest Cantoria mixture at each polyphony. Rows are reference voices, columns are 30-second segments, and colors are the identities assigned by whole-song spherical $k$-means. A row that keeps one color is a voice held on one track.}
\label{fig:tracking_supp}
\end{figure*}

The same procedure scores lower on jaCappella, $.936$ over 257 test mixtures. This gap does not come from song length, since no jaCappella test mixture exceeds two segments. The jaCappella test songs are withheld from training, whereas the Cantoria mixtures come from training songs. The numbers in these two paragraphs use an identity-label criterion, under which a segment counts as correct when it keeps the identity that its voice holds in most segments. The purity in Table~\ref{tab:deploy_main} uses the more permissive pitch-agreement criterion of the deployment evaluation and is correspondingly higher. Figure~\ref{fig:tracking_supp} shows what the procedure produces on individual Cantoria mixtures.

\paragraph{Reference-free tracking without SBCL.} Running the reference-free procedure of Table~\ref{tab:deploy_main} on one seed per objective, the oracle-to-reference-free gap stays at or below $.014$ pitch F1 with tracking purity above $.98$ for every SBCL variant and for the no-SBCL ablation, including no-SBCL at a gap of only $.014$ (Table~\ref{tab:reffree_objective}). Within a song the co-active voices are usually distinct enough for spherical $k$-means to separate them regardless of the training objective, so SBCL is not what enables reference-free within-song tracking. Its contribution is instead the cross-recording voice-type organization of Section~\ref{sec:voice_reid}: removing SBCL lowers voice-type retrieval on all three datasets (by 2 to 5 points for this seed), while singer retrieval is unchanged. The oracle pitch levels differ across rows because the runs are single seeds from two training setups and are not seed-matched. The gap and purity, which measure the assignment cost rather than the pitch level, are the comparable quantities.

\begin{table}[!htbp]
\centering
\small
\setlength{\tabcolsep}{4pt}
\begin{tabular}{@{}lcccc@{}}
\toprule
Objective & Oracle & Reference-free & Gap & Purity  \\
\midrule
Combined SBCL   & .919 & .909 & .010 & .990  \\
Cross-batch SBCL & .918 & .912 & .007 & .993  \\
No SBCL         & .908 & .894 & .014 & .982  \\
\bottomrule
\end{tabular}
\caption{Reference-free assignment cost by training objective, one seed each. The oracle-to-reference-free gap is small for all objectives, so SBCL is not what enables reference-free within-song tracking.}
\label{tab:reffree_objective}
\end{table}

\begin{table}[!htbp]
\centering
\small
\setlength{\tabcolsep}{1pt}
{\small%
\begin{tabular}{@{}lccc@{}}
\toprule
Voice-count det.\ (80 mix.) & jaCappella & Cantoria & ACappellaSet  \\
\midrule
Exact-$V$ match rate                & $.969$\ci{.018} & $.998$\ci{.005} & $1.000$  \\
Under-count rate                     & $.027$\ci{.015} & $.000$ & $.000$  \\
Over-count rate                      & $.004$\ci{.007} & $.002$\ci{.005} & $.000$  \\
Mean $V$ (GT/pred.)  & 2.88 / 2.85 & 2.55 / 2.55 & 2.49 / 2.49  \\
\bottomrule
\end{tabular}%
}
\caption{Unknown-$V$ voice-count detection on 80-mixture subsets, as means over six seeds with the 95\% confidence interval after $\pm$.}
\label{tab:vcount}
\end{table}

\paragraph{Unknown-$V$ deployment.} The reference-free numbers assume the number of active voices $V$ per mixture is known. We also test the harder unknown-$V$ regime, in which $V$ is detected from the model's own per-slot voicing activity: a slot counts as active in a 30\,s segment when its voicing probability exceeds $0.15$ on at least $30$ frames, and the per-mixture $V$ is the mean of the per-segment slot counts rounded to the nearest integer. On 80-mixture subsets, exact-match $V$-detection accuracy is $.969$ on the jaCappella test split, $.998$ on Cantoria, and $1.000$ on ACappellaSet (Table~\ref{tab:vcount}). The model therefore supports unknown-$V$ deployment on the three evaluated datasets without a separate voice-count predictor.

\paragraph{Pooled-set ceiling.} The pooled-set ceiling ignores per-voice attribution entirely and scores the per-frame union of predicted pitches against the union of reference pitches under the mir\_eval multipitch protocol (the slots-pooled row of Table~\ref{tab:overall}). It reaches $.936$ on jaCappella test, $.957$ on Cantoria, and $.926$ on ACappellaSet, $.025$--$.086$ above the corresponding per-voice oracle numbers. The ceiling represents the multi-pitch capability of the front end without any slot-level attribution, and the gap to the per-voice oracle is the cost of attributing each pitch to a specific voice, smallest on Cantoria and largest on jaCappella.

\section{Slot-Embedding Clustering: Protocol and Significance}
\label{app:cluster_protocol}

For Figure~\ref{fig:satb_align} and Section~\ref{sec:voice_reid}, each of the 200 jaCappella solo recordings is represented by the L2-normalized mean of its voiced slot embeddings in the 64-dimensional embedding space, and t-SNE is used only for visualization. With $k=5$ reference voice types, $k$-means yields ARI $0.559$, NMI $0.637$, and $72\%$ Hungarian-matched accuracy, compared with ARI $0.00$ when recordings are grouped by their raw slot indices. A 10{,}000-permutation test confirms that the observed voice-type clustering is significant at $p<10^{-4}$.

For singer identity, clustering the same embeddings into the 16 reference singers gives $0.410$ matched accuracy. This exceeds the voice-type-conditioned permutation null, which has a mean of $0.346$, a standard deviation of $0.016$, and a 95th percentile of $0.375$, but only by six points. A nearest-centroid probe is inconclusive because of the strong singer imbalance. It reaches $57.0\%$ accuracy, one point below the $58.0\%$ majority-class baseline. Thus, neither global $k$-means nor centroid classification provides convincing evidence for compact singer clusters.

In contrast, leave-one-out nearest-neighbor retrieval within voice type reaches $0.695$ top-1 accuracy, compared with a permutation null of $0.430$ and with $0.580$ for always predicting the most frequent singer of each part, with all five voice types exceeding their corresponding nulls. The contrast between clustering and retrieval suggests that singer identity is represented locally in the embedding space without forming compact, approximately spherical singer clusters. Consistently, the average lift over the permutation null is $0.266$ for retrieval but only $0.060$ for $k$-means.

This cross-recording singer analysis is distinct from the clustering used for reference-free deployment. Deployment separates only two to five simultaneously sounding voices within a single recording, where spherical $k$-means reaches $0.996$ tracking purity on Cantoria. Recovering 16 singer identities across 200 separate recordings is instead a substantially harder re-identification problem.

\section{Register Content of the Embedding}
\label{app:register_confound}
Voice type correlates strongly with pitch range, so a probe that identifies voice type may be reading register rather than voice quality. We test this in two directions (Table~\ref{tab:register}).

\begin{table}[!htbp]
\centering
\small
\setlength{\tabcolsep}{4pt}
\begin{tabular}{@{}lccc@{}}
\toprule
Dataset & F0 histogram & Embedding & Embedding $-$ F0  \\
\midrule
Cantoria     & $.964$ & $.964$ & $.821$  \\
jaCappella   & $.605$ & $.750$ & $.720$  \\
ACappellaSet & $.831$ & $.809$ & $.676$  \\
\midrule
jaCappella singer & --- & $.535$ & $.505$  \\
\bottomrule
\end{tabular}
\caption{Register controls for voice-type retrieval. The F0 descriptors use no model. The last column regresses mean log-pitch out of the embedding and repeats retrieval.}
\label{tab:register}
\end{table}

First we build model-free descriptors from the reference F0 of each solo recording, its mean log-pitch and its 360-bin pitch histogram, and run the same leave-one-out voice-type retrieval on them. On Cantoria and ACappellaSet these descriptors come close to or exceed the learned embedding, so on those datasets voice-type identification is largely explained by register alone. On jaCappella, which adds a Lead part whose range overlaps the others, the F0-only descriptors fall well short of the embedding.

Second we remove the register component from the embedding itself. We regress each recording-level embedding on its mean log-pitch with an intercept and keep the residual, the part that mean pitch cannot linearly explain, then repeat retrieval on that residual. Mean pitch accounts for part of the embedding variance ($R^2$ of $0.25$--$0.45$), and removing it affects the datasets differently. Voice-type accuracy changes little on jaCappella, and singer identification is likewise little affected, but voice-type accuracy drops by 13 to 14 points on Cantoria and ACappellaSet. On those two datasets the voice-type signal therefore leans substantially on register, whereas on jaCappella the embedding carries information beyond pitch range. We therefore stop short of calling it purely timbral and describe it as voice-discriminative rather than a timbre representation in the strict sense.

\begin{table*}[!htbp]
\centering
\setlength{\tabcolsep}{4pt}
\small
{\small%
\begin{tabular}{@{}lcccccc@{}}
\toprule
Dataset & \#rec & Classes & Chance & M0TET (PYIN) & M0TET (RMVPE) & ECAPA  \\
\midrule
Cantoria (Spanish)    & 56  & 4 (SATB)   & .250 & .946 & .964 & 1.000  \\
jaCappella (Japanese) & 200 & 5 (SATB-L) & .200 & .800 & .750 & .990  \\
ACappellaSet (Chinese)& 173 & 4 (SATB)   & .250 & .775 & .809 & .977  \\
\bottomrule
\end{tabular}%
}
\caption{Cross-recording voice-type retrieval on three solo datasets. ``M0TET (PYIN)'' replaces RMVPE with PYIN F0 targets, and the ECAPA column is a pretrained ECAPA-TDNN supervised reference on the same recordings.}
\label{tab:reid}
\end{table*}

\begin{table*}[!htbp]
\centering
\small
\setlength{\tabcolsep}{4pt}
{\small%
\begin{tabular}{@{}lccc@{}}
\toprule
Metric & M0TET (PYIN) & M0TET (RMVPE) & ECAPA-TDNN \\
\midrule
\multicolumn{4}{l}{\emph{Within-voice-type retrieval (permutation null .430)}} \\
Within-voice-type top-1               & .610 & .695 & .985  \\
Within-voice-type top-1 (cross-genre) & .435 & .475 & .855  \\
\midrule
\multicolumn{4}{l}{\emph{Verification EER ($\downarrow$, lower is better)}} \\
EER, all pairs               & .250 & .234 & .126  \\
EER, cross-genre pairs       & .258 & .240 & .134  \\
\bottomrule
\end{tabular}%
}
\caption{Within-voice-type singer retrieval and binary verification EER on jaCappella (200 solos, 16 singers). ECAPA-TDNN is shown as a supervised reference.}
\label{tab:within_vt_reid}
\end{table*}

\section{Unseen-Dataset Voice-Type Retrieval}
\label{app:unseen_corpus}
The voice-type retrieval probes in Section~\ref{sec:voice_reid} use solo recordings that are mostly from the training dataset, so they largely measure the organization of seen material. To test whether the voice-type structure transfers to a dataset absent from training, we evaluate the main model on the Dagstuhl ChoirSet, which contributes no data to training. We take 123 larynx-microphone recordings from 11 singers across the four SATB voice types, resampled to the model's 44.1\,kHz, and run the same cross-recording voice-type retrieval, using the model-predicted voicing rather than any reference F0. All-candidate top-1 reaches $0.992$ (Table~\ref{tab:dcs_retrieval}). The stricter cross-singer top-1, which restricts each query's neighbors to recordings by a different singer so that a match cannot be another take by the same singer, reaches $0.870$ against a chance of about $0.34$. The voice-type organization therefore transfers to an unseen dataset and unseen singers, not only to the training recordings.

\begin{table}[!htbp]
\centering
\small
\setlength{\tabcolsep}{5pt}
\begin{tabular}{@{}lc@{}}
\toprule
Protocol & Voice-type top-1  \\
\midrule
All candidates & $.992$  \\
Different singer only & $.870$  \\
Chance & $\approx.34$ \\
\bottomrule
\end{tabular}

\vspace{0.5em}
\begin{tabular}{@{}lcccc@{}}
\toprule
Reference $\downarrow$ / Predicted $\rightarrow$ & Alto & Bass & Soprano & Tenor \\
\midrule
Alto    & 27 & 0 & 0 & 0  \\
Bass    & 0 & 41 & 1 & 0  \\
Soprano & 0 & 0 & 27 & 0  \\
Tenor   & 0 & 0 & 0 & 27  \\
\bottomrule
\end{tabular}
\caption{Voice-type retrieval on the held-out Dagstuhl ChoirSet (123 larynx-microphone recordings, 11 singers), which contributes no training data. Cross-singer restricts each query's candidates to recordings by a different singer. The confusion matrix gives recording counts under the all-candidate protocol.}
\label{tab:dcs_retrieval}
\end{table}

\section{Within-Voice-Type Singer Retrieval and Verification EER}
\label{app:within_vt_reid}

The within-voice-type probe of Section~\ref{sec:voice_reid} restricts each query's candidate pool to recordings sharing its voice type, so every distractor is same-voice-type but different singer (Table~\ref{tab:within_vt_reid}). Within-voice-type top-1 stays well above the $.430$ permutation null of Appendix~\ref{app:cluster_protocol}, confirming that the embedding carries within-voice-type identity rather than just voice-type clustering. The complementary verification EER, which measures whether same-singer pairs are ranked above different-singer pairs by cosine similarity rather than by nearest-neighbor vote, remains about twice that of the supervised ECAPA reference ($.234$ against $.126$). This gap is the cost of training without singer labels.

\begin{figure*}[!htbp]
\centering
\includegraphics[width=\textwidth]{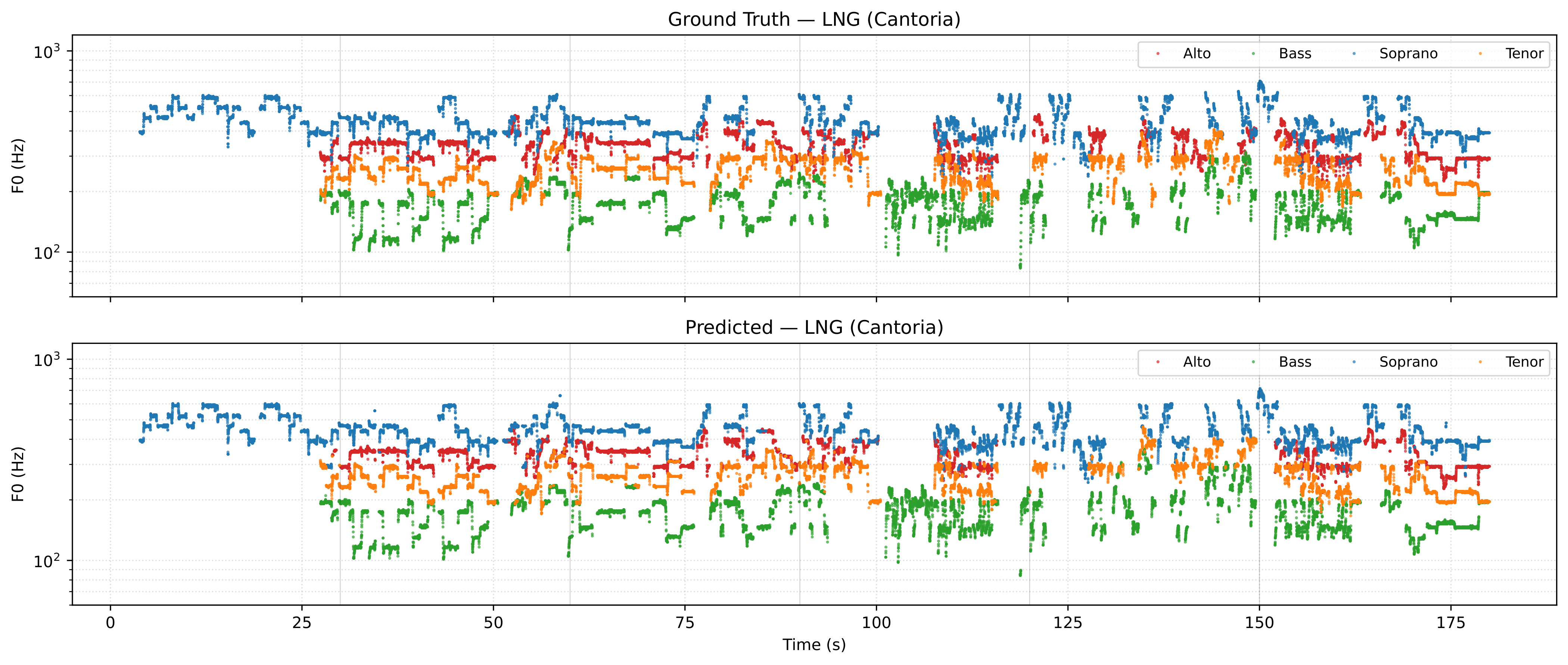}
\caption{Long-form prediction example on Cantoria LNG (six consecutive 30\,s segments), with reference F0 on top and predicted on bottom.}
\label{fig:lng}
\end{figure*}

\section{Song-Level Held-Out Retrieval}
\label{app:song_holdout}
The retrieval probes of Section~\ref{sec:voice_reid} query solo recordings that mostly appear in the training pool, all but the 50 jaCappella test-song solos, so they mainly quantify label-free organization rather than generalization to new songs. To measure the latter directly, we hold out roughly $30\%$ of the songs in each retrieval dataset, 12 of 40 jaCappella songs, 4 of 14 Cantoria songs, and 14 of 48 ACappellaSet songs, and remove \emph{every} record touching a held-out song from training, including within-song mixtures, cross-song mixtures, and solo entries. This drops the training pool from 4{,}456 to 2{,}951 records. We retrain from scratch on this reduced pool with the main configuration, verify that no held-out song leaks back into training, and then run voice-type retrieval on the 131 held-out solo recordings only.

Voice-type top-1 on unseen songs (Table~\ref{tab:song_holdout}) sits at three to four times the chance rates of the held-out queries ($.19$, $.20$ and $.24$) on all three datasets, and $9$ to $13$ points below the seen-song values obtained by the main model. The two settings differ in two ways: the held-out model sees a third less training data, and the held-out queries come from songs whose session acoustics and singers' renditions never appear in training. The gap therefore places an upper bound on how much of the seen-song retrieval reflects song-level familiarity, while the remaining margin over chance shows that voice-type structure does generalize to unseen songs. On the same 131 queries, main models that saw these songs reach $.677$, $.838$ and $.745$ (mean of five seeds), so most of the gap comes from the harder query set rather than from song familiarity.

\begin{table}[!htbp]
\centering
\small
\setlength{\tabcolsep}{4pt}
\begin{tabular}{@{}lccc@{}}
\toprule
Dataset & \#held-out queries & Held-out songs & Seen songs  \\
\midrule
jaCappella   & 60 & .617 & .750  \\
Cantoria     & 16 & .875 & .964  \\
ACappellaSet & 55 & .709 & .809  \\
\bottomrule
\end{tabular}
\caption{Voice-type retrieval on held-out songs, using a model retrained with every record touching a held-out song removed. Seen-song values are the main model of Table~\ref{tab:reid} and are not directly comparable, as the held-out model also trains on a third less data.}
\label{tab:song_holdout}
\end{table}

\section{Long-Form Qualitative Example}
\label{app:long_form}

Figure~\ref{fig:lng} shows a long-form predicted versus reference voice trajectory on Cantoria.
LNG is a 3-minute four-voice song processed as six consecutive 30\,s segments.
Predicted trajectories track the reference across all four voices and across multiple soprano and alto crossings.
Segment boundaries are marked by light grey vertical lines and produce no visible discontinuities in the predicted F0 trajectories.


\end{document}